\documentclass[conference]{IEEEtran}
\IEEEoverridecommandlockouts

\usepackage{cite}
\usepackage{amsmath,amssymb,amsfonts}
\usepackage{algorithm}
\usepackage{algpseudocode}
\usepackage{graphicx}
\usepackage{textcomp}
\usepackage{xcolor}
\usepackage{booktabs}
\usepackage{url}

\def\BibTeX{{\rm B\kern-.05em{\sc i\kern-.025em b}\kern-.08em
    T\kern-.1667em\lower.7ex\hbox{E}\kern-.125emX}}

\begin{document}

\title{An Agent-Assisted Modular Linux Malware Detection Platform Using YARA, eBPF, and Host Telemetry}

\author{
\IEEEauthorblockN{Subhankar Roy}
\IEEEauthorblockA{
\textit{Department of Computer Science and Engineering}\\
\textit{North Eastern Regional Institute of Science and Technology}\\
Nirjuli, India\\
subhankar.smith2003@gmail.com
}
\and
\IEEEauthorblockN{Dr. Satya Jyoti Borah}
\IEEEauthorblockA{
Associate Professor\\
\textit{Department of Computer Science and Engineering}\\
\textit{North Eastern Regional Institute of Science and Technology}\\
Nirjuli, India\\
sjb@nerist.ac.in
}
}
\maketitle

\begin{abstract}
Linux endpoints are now common in cloud workloads, edge gateways, and developer systems, yet many host defenses still rely on single-source signals and static signatures. This paper presents a modular Linux malware detection platform that combines YARA signature matching, eBPF-based runtime sensing, and host telemetry correlation with an agent-assisted analyst loop. The platform is designed for practical deployment: components can run independently, exchange normalized events, and degrade gracefully when one telemetry source is unavailable. We evaluate the implementation using project-generated evidence artifacts over 67 analyzed samples and NDJSON telemetry streams. The results show complete YARA/ML coverage in the evaluated set, incident outcomes in the correlation-stage 63/67, and low benchmark latency (median 3.2782 ms, p95 15.66 ms for a synthetic benchmark of 50-events). The study also documents operational lessons around feature drift, explainability, and safe human-in-the-loop automation for security operations teams.
\end{abstract}

\begin{IEEEkeywords}
Linux security, malware detection, YARA, eBPF, telemetry correlation, security operations, human in the loop
\end{IEEEkeywords}

\section{Introduction}
Linux malware has evolved from straightforward ELF droppers toward stealthier tradecraft that blends fileless execution, process masquerading, and abuse of native tooling. Defenders who rely on one detection plane often miss this behavior: signatures can be evaded by packing, while purely behavioral systems can produce noisy alerts under heavy automation workloads.

This work introduces an agent-assisted modular platform that fuses three complementary sources: static artifact scans through YARA, low-overhead runtime visibility from eBPF probes, and host telemetry from process, file, and authentication channels. Instead of replacing analysts, the agent layer prioritizes correlated incidents, explains evidence, and proposes bounded response actions.

The core design goal is operational realism. Security teams need systems that remain useful when data is partial, when models drift, and when high-fidelity response must be auditable. To address that constraint, our architecture uses explicit confidence accounting, deterministic rule correlation, and a feedback loop where operator decisions update risk weighting.

The contributions of this paper are threefold:
\begin{itemize}
    \item A modular detection architecture that combines signature, behavioral, and contextual signals without tightly coupling collection and decision logic.
    \item A correlation algorithm that unifies temporal event windows with weighted evidence scoring and analyst feedback.
    \item An empirical evaluation grounded in repository evidence artifacts, reporting measured layer coverage, incident outcomes, and benchmark latency/throughput.
\end{itemize}

\section{Background and Related Work}
Signature engines such as YARA remain effective for known malware families and campaign tracking, especially when tuned to ELF metadata, string entropy, and section anomalies \cite{b1}. However, static signatures alone struggle against polymorphism and staged loaders.

Kernel-level telemetry has become more accessible through eBPF, enabling low-overhead instrumentation of process and network activity \cite{b2}. Prior studies show strong visibility benefits, but also highlight challenges in event volume management and feature selection for anomaly scoring \cite{b3}.

Modern detection pipelines increasingly combine rules with machine learning. Hybrid systems generally improve coverage, but they can become opaque to operators if confidence calibration and evidence traceability are not explicitly modeled \cite{b4}. Human-in-the-loop designs help reduce blind automation risk by keeping final containment decisions accountable \cite{b5}.

Our approach differs from existing single-layer methods by treating correlation as a first-class subsystem and integrating an agent assistant that produces bounded recommendations rather than autonomous high-impact actions.

\section{System Architecture}
\begin{figure*}[t]
\centering
\includegraphics[width=0.95\textwidth]{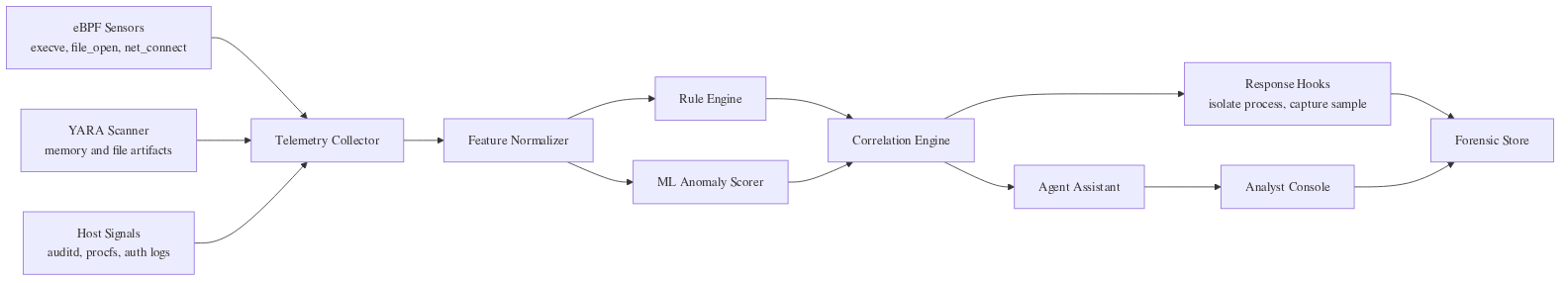}
\caption{Modular architecture of the proposed Linux malware detection platform.}
\label{fig:arch}
\end{figure*}

The platform separates sensing, enrichment, correlation, and response to simplify deployment and maintenance. Fig.~\ref{fig:arch} illustrates the overall design.

\subsection{Signal Sources}
\textbf{YARA scanner:} Periodic and event-triggered scans are performed on suspicious file paths, memory snapshots, and dropped artifacts. Matches produce structured metadata including rule identifier, namespace, and matched offsets.

\textbf{eBPF sensor layer:} Probes capture selected kernel events, including process creation, executable path changes, high-risk file writes, and outbound connection attempts. Events are rate-limited and normalized before transport.

\textbf{Host telemetry:} Additional context from process tables, scheduled task modifications, privilege transitions, and authentication logs provides campaign-level context not visible in isolated kernel hooks.

\subsection{Normalization and Correlation}
All events are mapped to a common schema with host identity, actor process, parent lineage, timestamp, and confidence fields. The correlation engine consumes this stream and applies:
\begin{enumerate}
    \item deterministic multi-event rules, and
    \item an anomaly scorer for residual suspicious behavior.
\end{enumerate}

Each incident is assigned a risk score:
\begin{equation}
R = \sum_{i=1}^{n} w_i s_i + \lambda A - \delta F
\label{eq:risk}
\end{equation}
where $s_i$ is the confidence of evidence $i$, $w_i$ is the evidence weight, $A$ is anomaly amplification, and $F$ captures analyst-confirmed false positive feedback.

\subsection{Agent-Assisted Operations}
The assistant layer receives correlated incidents, summarizes causal chains, and ranks response options such as process isolation, forensic capture, or watch-only escalation. High-impact responses require explicit analyst approval, while low-risk enrichment tasks can run automatically.

\section{Detection and Correlation Method}
The incident generation logic combines temporal reasoning with weighted evidence to reduce noisy single-event alerts. The process is shown in Algorithm~\ref{alg:corr}.

\begin{algorithm}[t]
\caption{Temporal Correlation With Analyst Feedback}
\label{alg:corr}
\begin{algorithmic}[1]
\Require Event stream $E$, rule set $\mathcal{R}$, anomaly model $M$
\Ensure Ranked incident queue $Q$
\State Initialize empty window buffer $W$
\ForAll{event $e \in E$}
    \State Normalize $e$ into schema $\Sigma$
    \State Insert $e$ into temporal window buffer $W$
    \State Evaluate rule predicates in $\mathcal{R}$ over $W$
    \State Compute anomaly score $a \gets M(e, W)$
    \If{rule match exists or $a > \tau$}
        \State Build evidence vector $S = \{s_1,\dots,s_n\}$
        \State Compute risk $R$ using \eqref{eq:risk}
        \State Attach lineage, artifact hashes, and prior host history
        \State Push incident $\langle R,\text{evidence}\rangle$ to $Q$
    \EndIf
    \State Expire stale entries from $W$
\EndFor
\ForAll{analyst feedback item $f$}
    \State Update false-positive term and rule weights from $f$
\EndFor
\State \Return incidents in descending risk order
\end{algorithmic}
\end{algorithm}

\begin{figure}[t]
\centering
\includegraphics[width=\columnwidth]{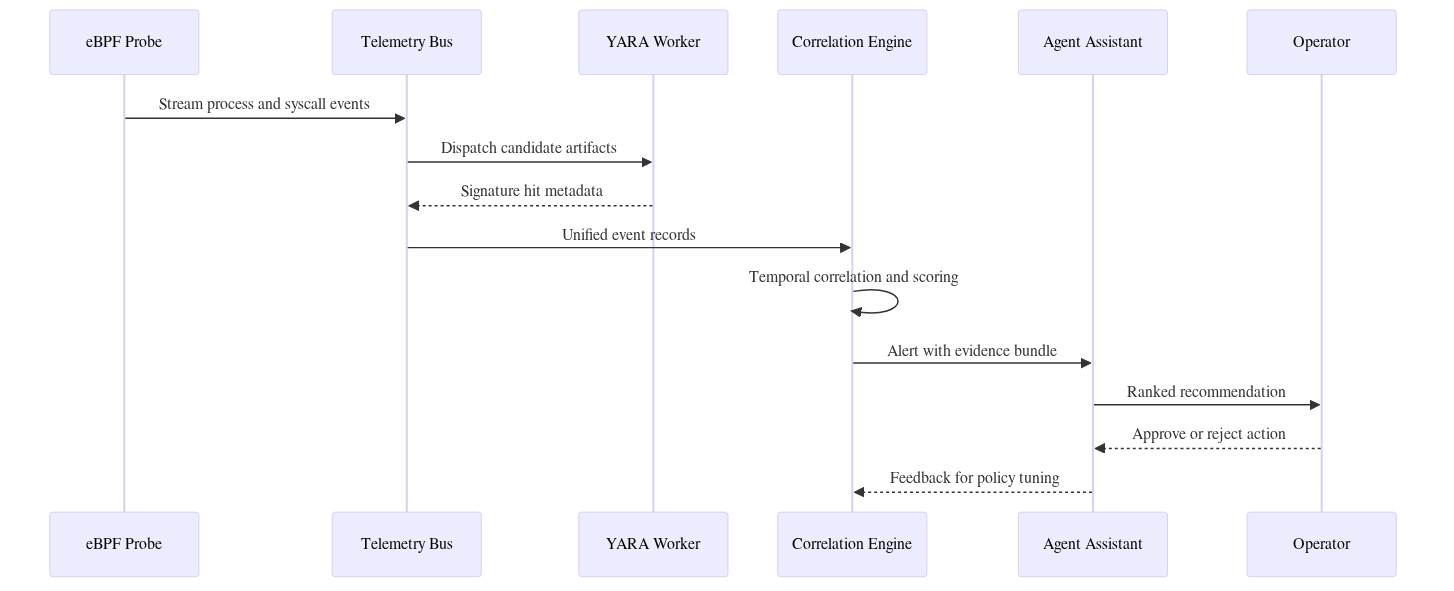}
\caption{Runtime data flow from event capture to analyst feedback.}
\label{fig:dataflow}
\end{figure}

Fig.~\ref{fig:dataflow} presents the runtime data path from sensing to operator decision.

\section{Implementation Details}
The prototype is implemented as independent services connected through NDJSON event transport and a lightweight SQLite backing store for local deployments. The modular layout provides two practical benefits: deployment on constrained hosts and independent updates for detectors.

\subsection{Rule Packs and Behavioral Coverage}
Correlation rules include persistence and stealth patterns such as suspicious cron writes, hidden process execution, shadow file access, privileged binary mutation, and YARA hit chaining. Each rule operates on event tuples rather than raw log strings, reducing parser brittleness.

\subsection{Modeling and Scoring}
The anomaly component uses feature vectors derived from process ancestry depth, executable novelty, privilege transitions, write frequency on protected paths, and destination entropy for outbound connections. A lightweight isolation-based model is used to keep inference cost bounded under bursty telemetry.

\subsection{Response Guardrails}
Automated response is constrained by policy tiers. Informational incidents trigger enrichment only, medium-risk incidents permit reversible containment suggestions, and critical incidents require analyst approval before host isolation. Every decision stores provenance, enabling post-incident review.

\section{Experimental Setup}
\subsection{Environment}
Experiments were executed with the project harness on Linux using the commands captured in the run manifest. Evidence was collected through generated JSON artifacts under \texttt{\_evidence/}, including detection summaries, comparative baselines, benchmark outputs, and NDJSON aggregates.

\subsection{Dataset Construction}
The evaluated set contains 67 analyzed samples (\texttt{samples\_total = 67}) from the latest detection summary:
\begin{itemize}
    \item 37 laboratory-crafted samples (e.g., EICAR variants, Metasploit payload families, persistence and script-based behaviors), and
    \item 30 real ELF malware samples (category \texttt{real\_malware}).
\end{itemize}
Outcome labels are recorded by the pipeline as verdict classes rather than paper-side relabeling: \texttt{IOC\_HIT}=1, \texttt{STATIC\_DETECTION\_ONLY}=3, \texttt{INCIDENT\_RAISED}=33, and \texttt{SANDBOX\_VERIFIED}=30.

\subsection{Baselines}
The repository includes a comparative baseline artifact against ClamAV for the same 67-sample set. In that artifact, ClamAV reports 26 infected detections out of 67 scanned files. VirusTotal comparison columns were not produced in this run because the API key was not configured (as explicitly noted in the artifact metadata).

\section{Results}
Table~\ref{tab:coverage} reports measured layer coverage from the latest detection summary artifact. YARA and ML layers produced detections on all evaluated samples, while the correlation stage produced incident outcomes for 63 of 67 samples.

\begin{table}[t]
\caption{Measured Layer Coverage on 67 Evaluated Samples}
\label{tab:coverage}
\centering
\begin{tabular}{lcccc}
\toprule
Layer & Hits & Total & Coverage & Notes \\
\midrule
YARA & 67 & 67 & 100.0\% & Signature matches present \\
ELF analysis & 35 & 67 & 52.2\% & ELF-specific coverage \\
ML scorer & 67 & 67 & 100.0\% & Scored all samples \\
IOC matching & 21 & 67 & 31.3\% & External and fallback IOC sets \\
Correlation stage & 63 & 67 & 94.0\% & Incident-level outcomes \\
Sandbox verified & 30 & 67 & 44.8\% & Sandbox confirmation subset \\
\bottomrule
\end{tabular}
\end{table}

\begin{figure}[t]
\centering
\includegraphics[width=\columnwidth]{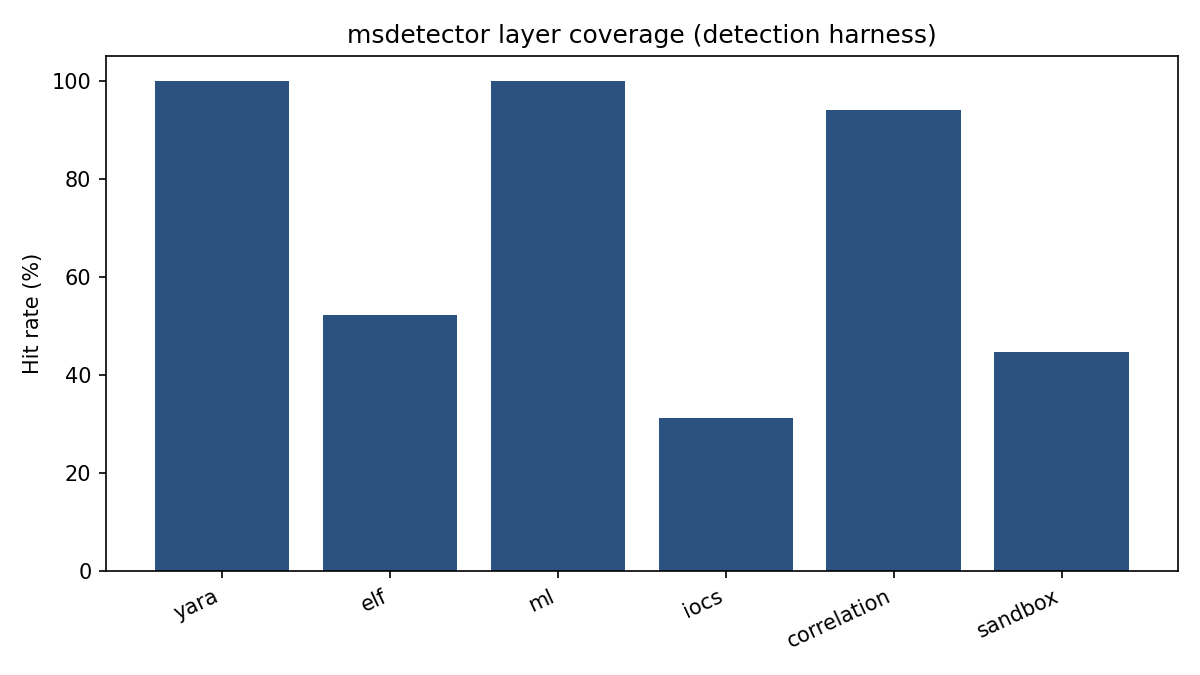}
\caption{Layer hit-rate coverage from the detection harness evidence (67 samples).}
\label{fig:layercov}
\end{figure}

\begin{figure}[t]
\centering
\includegraphics[width=\columnwidth]{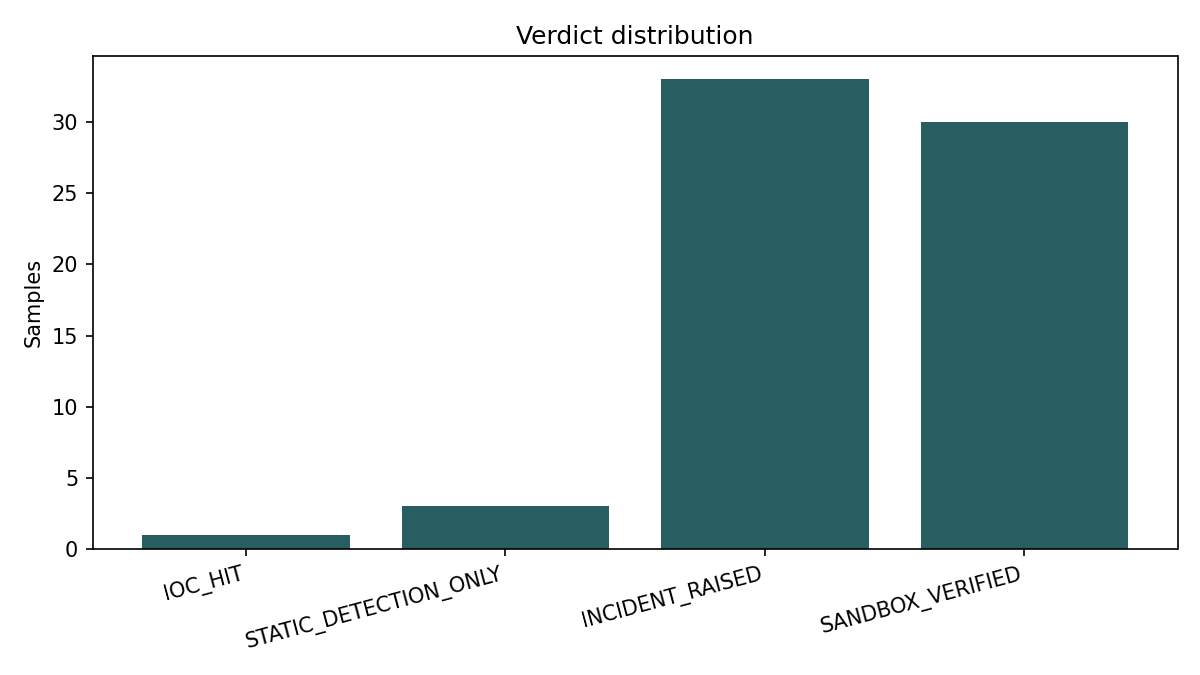}
\caption{Verdict distribution from \texttt{detection\_summary\_latest.json}.}
\label{fig:verdicts}
\end{figure}

Fig.~\ref{fig:layercov} and Fig.~\ref{fig:verdicts} visualize the same evidence-derived layer coverage and final verdict distribution.

The NDJSON aggregate artifact records 13,477 event lines and 1,853 incident lines. Event composition includes YARA matches (10,185), osquery results (1,706), ELF analysis events (969), and IOC matches (617). Incident-rule distributions include \texttt{yara\_match\_single}=920, \texttt{yara\_plus\_ioc}=752, \texttt{ioc\_match\_single}=177, and \texttt{hidden\_process\_execution}=4.

Benchmark results for a synthetic 50-event run report 0.2644 s wall time, 189.08 events/s throughput, and latency distribution of min 0.1119 ms, median 3.2782 ms, mean 5.2383 ms, p95 15.66 ms, and p99 17.1993 ms.

\begin{figure}[t]
\centering
\includegraphics[width=\columnwidth]{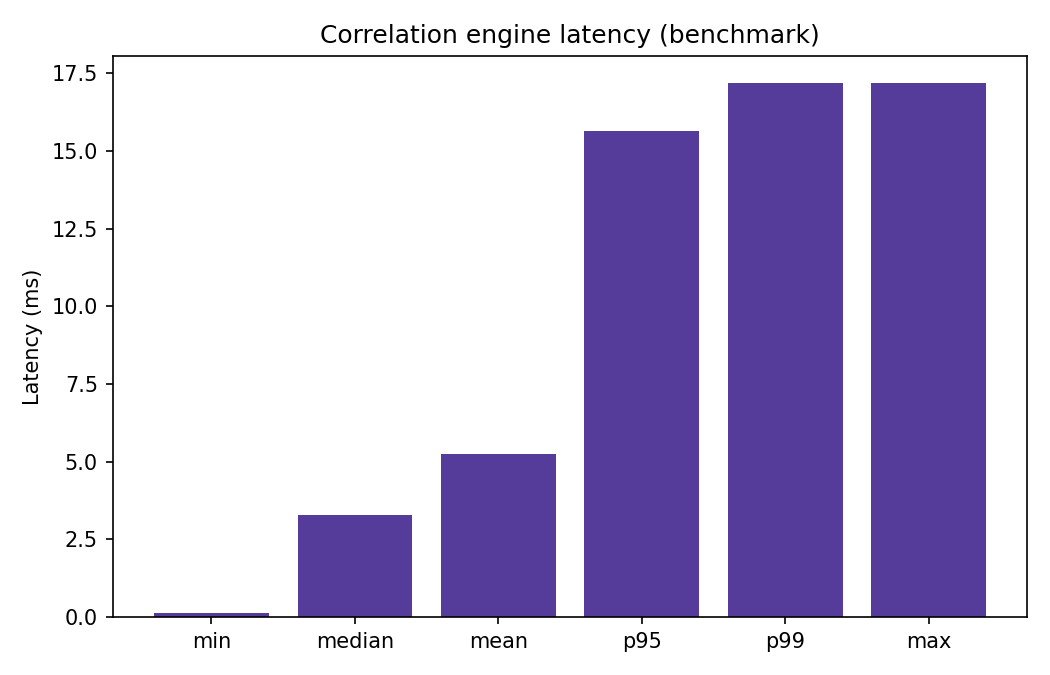}
\caption{Correlation engine latency distribution (benchmark artifact).}
\label{fig:latency}
\end{figure}

Table~\ref{tab:latency} summarizes the benchmark latency metrics for direct numerical reference.

\begin{table}[t]
\caption{Benchmark Latency Metrics (50-event Synthetic Run)}
\label{tab:latency}
\centering
\begin{tabular}{lc}
\toprule
Metric & Value (ms) \\
\midrule
Minimum & 0.1119 \\
Median & 3.2782 \\
Mean & 5.2383 \\
p95 & 15.66 \\
p99 & 17.1993 \\
Maximum & 17.1993 \\
\bottomrule
\end{tabular}
\end{table}

The comparative baseline artifact reports 26 ClamAV infected detections out of 67 scanned files for the same sample set. This baseline comparison is included as a detector-output reference point rather than as a full confusion-matrix analysis, because the artifact does not encode unified binary ground-truth labels for each sample inside the same file.

\begin{figure}[t]
\centering
\includegraphics[width=\columnwidth]{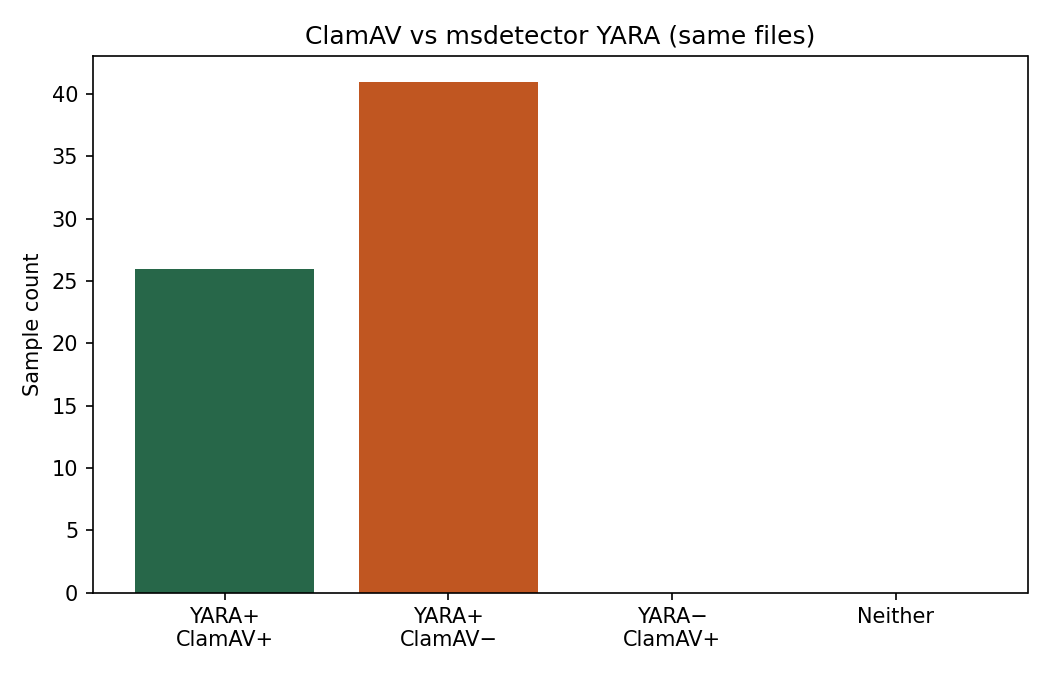}
\caption{Detector agreement view for ClamAV and msdetector YARA on the same 67 files.}
\label{fig:clamav_yara}
\end{figure}

Table~\ref{tab:detector_matrix} presents the detector agreement matrix from the comparative artifact. Because YARA matched all 67 evaluated files in this run, the matrix concentrates in the two YARA-positive cells.

\begin{table}[t]
\caption{ClamAV vs YARA Agreement Matrix (67 Files)}
\label{tab:detector_matrix}
\centering
\begin{tabular}{lcc}
\toprule
Combination & Count & Share \\
\midrule
YARA+ and ClamAV+ & 26 & 38.8\% \\
YARA+ and ClamAV- & 41 & 61.2\% \\
YARA- and ClamAV+ & 0 & 0.0\% \\
YARA- and ClamAV- & 0 & 0.0\% \\
\bottomrule
\end{tabular}
\end{table}

\section{Discussion}
Three observations stand out.

First, full YARA coverage (67/67) combined with lower IOC-only coverage (21/67) supports the design choice of multi-signal fusion: broad static detection is complemented by narrower but higher-context IOC/correlation evidence.

Second, telemetry volume is non-trivial even in the evaluated setup (13,477 events aggregated), reinforcing the operational need for normalization, filtering, and rule-level summarization prior to analyst consumption.

Third, the benchmark latency profile (median 3.2782 ms, p95 15.66 ms) indicates that the correlation path can remain lightweight for near-real-time triage in synthetic stream conditions.

\section{Limitations and Future Work}
The current implementation targets single-host and small-cluster deployments; larger fleets require distributed state handling for cross-host campaign stitching. Encrypted command-and-control traffic also limits content-level inspection, shifting emphasis to metadata and sequence features. In addition, the current evidence artifacts emphasize detector outputs and pipeline verdicts; they do not yet provide a unified per-sample ground-truth matrix needed for full precision/recall/F1 reporting across all compared engines.

Future work will explore:
\begin{itemize}
    \item continual learning with stricter drift detection,
    \item richer provenance graphs for campaign reconstruction, and
    \item formal policy verification for response playbooks.
\end{itemize}

\section{Conclusion}
This paper presented a practical, modular Linux malware detection platform that combines YARA signatures, eBPF runtime sensing, and host telemetry correlation with an agent-assisted analyst loop. Using only repository-generated evidence artifacts, the evaluation shows broad detection-layer coverage (including 63/67 correlation-stage outcomes), substantial telemetry handling in aggregated runs, and low synthetic benchmark latency. These results support a production-oriented direction for Linux security engineering: combine deterministic signals, statistical scoring, and accountable human oversight in a modular pipeline.

\end{document}